\documentclass[aps,prb,twocolumn,showpacs,superscriptaddress]{revtex4-2}

\usepackage{amsmath,amssymb}
\usepackage{bm}
\usepackage{verbatim}
\usepackage{graphicx}
\usepackage{dcolumn}
\usepackage{amstext}
\usepackage{mathptmx}
\usepackage{verbatim}
\usepackage[colorlinks,citecolor=blue,bookmarks]{hyperref}
\usepackage{times}
\usepackage{xcolor}
\usepackage{color,soul}
\begin{document}





\title{ Thermally robust and fragile surface states in  the magnetic Weyl semimetal Co$_3$Sn$_2$S$_2$ }



\author{Himanshu Lohani}
\affiliation {Universite Paris-Saclay, CNRS, Laboratoire de Physique des Solides, 91405, Orsay, France}
\affiliation{Experimentelle Physik VII and Würzburg-Dresden Cluster of Excellence ct.qmat, Universität Würzburg,
Am Hubland, D-97074 Würzburg, Germany}

\date{\today}
\begin{abstract}
By using angle resolved photoelectron spectroscopy (ARPES), we investigate
surface electronic structure of magnetic Weyl semimetal Co$_3$Sn$_2$S$_2$ 
focusing around the K points, where surface states related to  Fermi arcs are predicted by density functional theory (DFT)
calculations. The Fermi arc picture is sensitive to the different terminations (S, Sn and Co).
The surface states connectivity between the Weyl points is not very clear in the S terminated face
contrary to the Sn and Co terminations, where the Fermi arcs are quite apparent
exhibiting  connectivity  between the Weyl points located intra and inter Brillouin zones respectively. 
We identify three surface states (SS1, SS2 and SS3) in our ARPES data showing resemblance with the DFT predicted 
surface states of S, Sn and Co terminations. The SS2 is more robust in comparison to the SS3 against the
changes developed by the thermal cycle and doping. 
This different behaviour possibly related to the different surface potential between the Sn and Co terminated 
surfaces. These results provide direct experimental insight about the  variation of the  surface state scenario
 among the  three terminations as suggested by the DFT calculations, 
 which could have implications on the Fermi arc stability occurred at the different surface terminations.

\end{abstract}



\maketitle


\section{Introduction}
    
 Among the recently discovered topological materials,   Co$_3$Sn$_2$S$_2$ has 
 attracted a lot of attention due to its intrigue character {\it i. e.} the existence of  non-trivial  
 topological band structure  with the magnetism and moderate electronic correlations.
 The anomalous Hall measurements confirm its Weyl semimetallic nature\cite{ahc,lei}
 The Co atoms in this compound   are tied in a kagome fashion that
  exhibit the ferromagnetic ordering at T$_c$ $\simeq$ 177 K \cite{wei}.
 While, the importance of    electronic correlations has been revealed by a renormalization factor 
 that is needed for matching the experimentally observed bands in ARPES
 measurements  to  DFT predicted bands\cite{yuvil}.
 The same comparative study also endorses the existence of  Weyl band in Co$_3$Sn$_2$S$_2$.
 Tuning of this Weyl band via doping has also been considered an important aspect
 associated with this compound which has been widely explored\cite{heli,jack,kasim,hasan1,behnia_ahc}, like in 
 transport measurements\cite{In,Fe,Fe1,ni,Ni1}.
 However, the doping dependent changes are not simple in this compound, like a simple linear shift 
 of the electronic bands in energy scale. Because  the magnetic strength can also be affected
 by the  dopants and we have revealed this vital fact in our previous ARPES investigation\cite{HL}.
 
 The hallmark feature of the Weyl semimetal is the Fermi arc  
 which connects two Weyl points (WPs) of different parity\cite{weylrev,tas,tap}. 
 In Co$_3$Sn$_2$S$_2$,  the (001) surface can have three  possible terminations,
  which are made of Sn, S and Co atoms. The Fermi arc on the Sn and Co terminated surfaces have connectivity between the
two WPs located in the same Brillouin zone (BZ) and alternative BZs respectively\cite{rajib,rossi}. 
Scanning tunneling measurements (STM) have identified experimentally the surfaces of the three different
terminations and their quasiparticle interference patterns support the DFT prediction of the intra and inter BZ connectivity 
of the Fermi arc between Sn and Co faced surfaces\cite{rajib}. Mapping of this DFT predicted picture directly
in the momentum space by ARPES is tricky  due to  the location of  WPs,  which is $\sim$ 60 meV above Fermi level (E$_F$).
Therefore, only a trace of the Fermi arc remain in the occupied region  {\it i. e.} below  E$_F$\cite{Sun}.
Furthermore, the matrix element effects make intensity distribution  in the ARPES data of Co$_3$Sn$_2$S$_2$ quite complicated
as a function of photon energy and polarisations. 

Despite these experimental challenges, there are few ARPES attempts to decipher the
Fermi arc related  surface states\cite{yuvil1,hasan,vishik,rossi}.
In the ARPES data, Liu {\it et al.} have shown the  Fermi arc contour around  the K point. The surface state related to this
Fermi arc exhibits a linear dispersion limited to a small binding energy of $\sim$ 100 meV as expected for the Sn terminated face from
the DFT calculations\cite{yuvil1}. This surface state does not vanish above  T$_c$, rather it persists the same linear
 dispersion across  T$_c$ with a gradual  shifting in energy scale by increasing the sample temperature. This behaviour is explained as a smooth
 transformation  of the Fermi arc surface state to a Z$_2$ type topological surface state\cite{yuvil}.
 On the other hand, Belopolski {\it et al.} have claimed a different state as the Fermi arc feature which only exists
 in the low temperature (20 K) but not at the high temperature (220 K)\cite{hasan}. 
 Rossi {\it el al.} have also  identified the Fermi arc state at 30 K that moves
 towards the K point at 135 K and disappears at T$_c$\cite{vishik}.  Recently, Mazzola {\it el al.} 
 have attempted to characterise the surface states of Sn and S terminations  by using micro-ARPES and detailed DFT studies
 and confirm different connectivity of the Fermi arc for these two terminations\cite{rossi}.
All these facts make investigation of the surface electronic structure of this compound highly relevant
in the field of magnetic Weyl semimetal.

We investigate all the possible electronic states which are anticipated around the K point   in
Co$_3$Sn$_2$S$_2$  by employing different  photon energies, polarisations, sample orientations and thermal cycle.
It is expected from the bulk bands to show photon energy dependent shifting due to k$_z$ dispersion
as well as temperature dependent movement because of the change in magnetic structure.
These changes  should be robust
under the thermal cycle. Our ARPES data confirm these predictions for the near E$_F$ bulk band $\beta$.
On the other hand, the states  confined to  crystal surfaces  should remain independent of photon energy due to 
lack of the k$_z$ dispersion and also their existence can be affected under the thermal cycle because of the change in the surface
quality. Three surface states (SS1, SS2 and SS3) are identified in our ARPES data
which show resemblance with the DFT predicted surface states of S, Sn and Co terminations.
Out of them two are robust (SS1 and SS2) and one is fragile (SS3) with respect to the thermal cycle. 
Similarly, only the SS2 signature  is found in hole (Fe and In) doped compounds. 
 These findings reveal the termination dependent surface electronic structure of 
Co$_3$Sn$_2$S$_2$, which can play an important role for the Fermi arc stability.

\section{Experimental  details}
ARPES experiments were performed CASSIOPEE-B-ARPES beamline at SOLEIL synchrotron by using
linear horizontal (LH), linear vertical (LV), circularly right (CR) and circularly left (CL) polarisations.
The photoemitted electrons were analysed by SCIENTA-R4000  analyser and  a liquid He based cryostat was used to control
 the sample temperature.  The samples were cleaved {\it in-situ} and measured under ultra high vacuum condition
at base pressure $\sim$ 5.0 $\times$ 10$^{-11}$ mbar. The resolutions were $\sim$ 15 meV and
0.2$^\circ$ for energy and momentum respectively. Samples were set to three orientations {\it i. e.}
GK1, GK2 and GK3 which correspond to azimuthal angles $\phi$ = 0.0$^\circ$, 60$^\circ$ and 30$^\circ$
respectively. Schematic of experimental configuration is discussed in Supp. Info. I, FigS1.
We used high quality single crystals of Co$_3$Sn$_2$S$_2$ and  its doped compounds
Co$_3$Sn$_{1.56}$In$_{0.44}$S$_2$ and   Co$_{2.58}$Fe$_{0.42}$Sn$_2$S$_2$ for measurements, and 
WIEN2K code\cite{wien2k} was used for  density functional theory (DFT) calculations. 
The DFT calculated bands are renormalized b a factor of 1.4 to match with the experimental
band found in ARPES data. More details on the 
sample properties and calculations can be found in our earlier work\cite{HL}.

\section{Results and Discussion}    
    
\subsection{Bulk band $\beta$ }    

\begin{figure*}
\includegraphics[width=10cm,keepaspectratio]{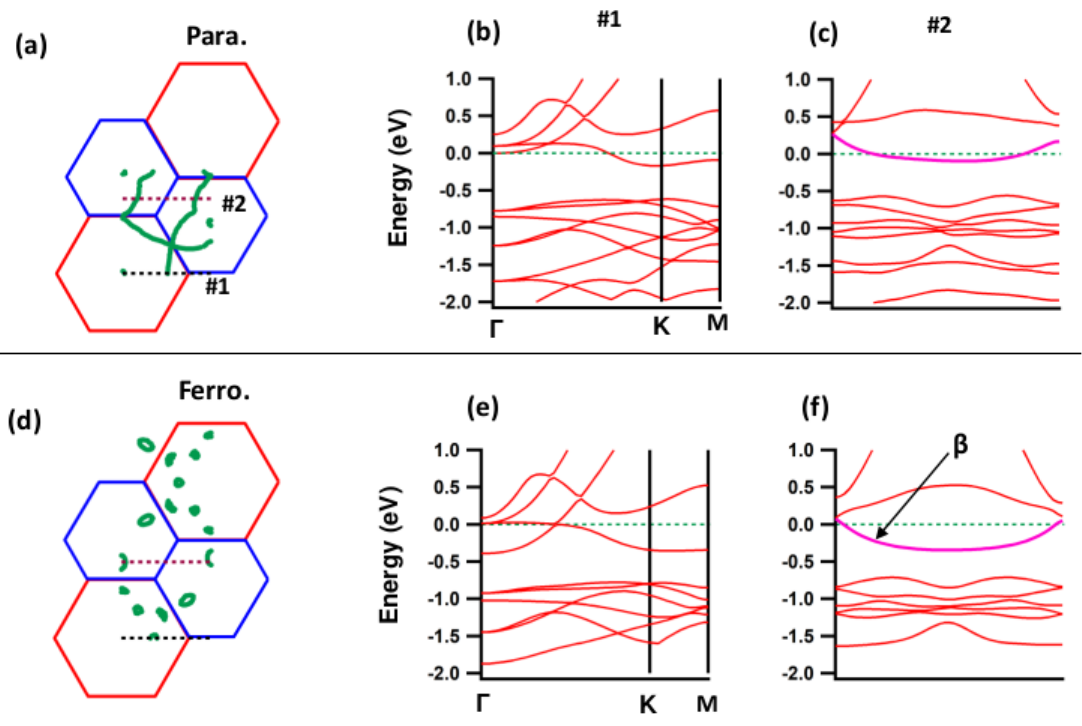}
\caption{\label{fig0}(a and d) Projection of Co$_3$Sn$_2$S$_2$ bulk BZ  
 at k$_x$ and k$_y$ plane, where centre BZ (blue colour hexagon) corresponds to the k$_z$ = 0,
    whereas the adjacent BZ (red colour hexagon) represents to the k$_z$ = $\pm$ 2/3.
 The black and maroon dotted lines indicate cut \#1 and \#2 respectively.
 DFT calculated band structure is depicted (b/e) and (c/f) along the cut \#1 and \#2 for
 paramagnetic/ferromagnetic case respectively. The green colour dotted line in
 (b, c, e and f) denotes E$_F$, while the band that crosses E$_F$ in (c and f) is highlighted
 by magenta colour and labelled as $\beta$ band.
 Fermi surface formed by this $\beta$ band is depicted in (a and d) as the green colour data points.
  }
\end{figure*}

\begin{figure*}
\includegraphics[width=12cm,keepaspectratio]{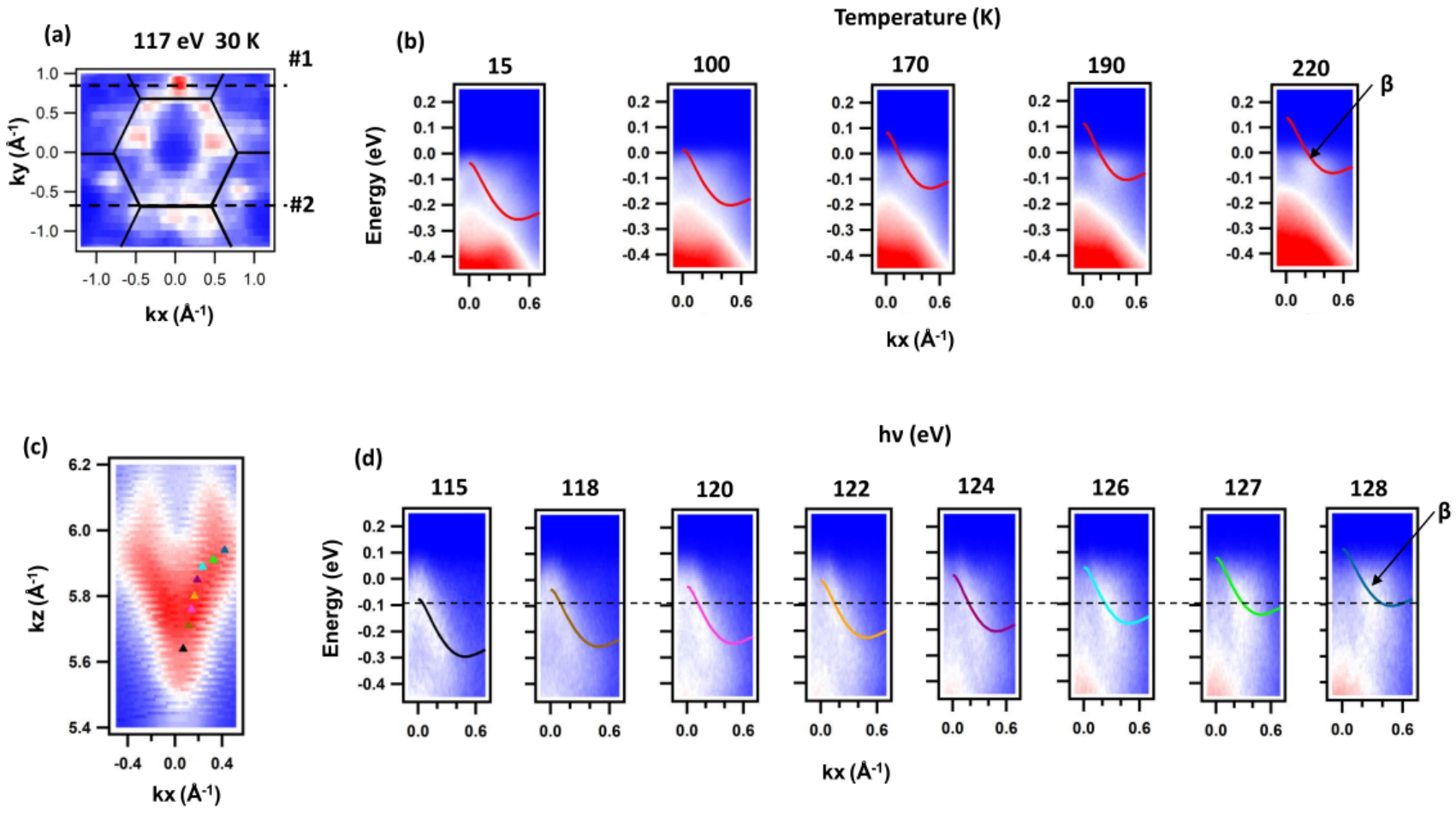}
\caption{\label{fig1}(a) FS of Co$_3$Sn$_2$S$_2$ taken 
 at the GK1 orientation by using LH polarised light of 117 eV at temperature 30 K, where
dotted lines represent positions of cut \#1 and \#2.  
(b) ARPES images along the cut\#1  for  temperature range  (15 - 220 K). 
(c) FS in the k$_x$-k$_z$ plane obtained by varying the photon energy along the cut\#1.
(d) ARPES images along the cut\#1 for  photon energies (115 -128 eV).
In these ARPES images,  DFT predicted band  is overlaid to indicate 
shifting of the bulk $\beta$ band by variation of  temperature and photon energy. 
In  (c) the bulk $\beta$ band position is  marked by triangles corresponding to  different photon energies    to
 guide the eye for the k$_z$ dispersion of the $\beta$ band. }
\end{figure*}

    Fig.\ref{fig0}(a) shows  two dimensional (k$_x$ and k$_y$) projection of three
    dimensional (k$_x$, k$_y$ and k$_z$) bulk BZ of Co$_3$Sn$_2$S$_2$ for
    k$_z$ = 0. The centre part (blue colour hexagon) corresponds to the k$_z$ = 0,
    whereas the adjacent BZ (red colour hexagon) represents  the k$_z$ = $\pm$ 2/3 due to
   the  three dimensional structure of bulk BZ. In this plot the black (\#1) and maroon (\#2)
    colour dotted lines indicate the K-directions along which the DFT calculated
    band structure is displayed in Fig.\ref{fig0}(b) and (c) respectively for the paramagnetic case.
     Among the various bands, mainly two bands are located in the vicinity of
     E$_F$ (Fig.\ref{fig0}(b)) along the cut\#1. However, this band structure modifies along the
     cut \#2 and exhibits a clear crossing of the bulk band (marked by magenta colour)
     to E$_F$. This crossing of the bulk band in the k$_x$ and k$_y$ plane is depicted in 
    Fig.\ref{fig0}(a) as a green colour data points. These paramagnetic bands are splitted in the
    ferromagnetic state. In the lower panel (Fig.\ref{fig0}(d-f)) results are shown
    for spin-up bands. It is quite evident from Fig.\ref{fig0}(f) that due to
    magnetic splitting the spin-up band (labelled as $\beta$), which crosses to  E$_F$ is shifted to deeper binding 
    energy as compared to the paramagnetic case. Therefore, the FS picture is also modified
    significantly in Fig.\ref{fig0}(d) as compared to Fig.\ref{fig0}(a).
    In addition, one can notice a distinct energy gap region at E$_F$ around the K point in 
    Fig.\ref{fig0}(e). According to the DFT calculations, this region hosts surface states which
    we will discuss in subsequent sections. While in the following paragraph, we compare the 
    DFT predicted bulk $\beta$ band with our ARPES results.

 Fig.\ref{fig1}(a) shows FS of Co$_3$Sn$_2$S$_2$ taken 
 at GK1 orientation and 30 K by using LH polarised light of 117 eV which corresponds to 
 k$_z$ $\simeq$ 0. In this FS,
a bright spot  is observed  close to the M point. 
 ARPES images belonging to this spot (cut\#1) are displayed in Fig.\ref{fig1}(b) for  temperature range 30 K to 220 K.
 In the 30 K image,  the ARPES intensity pattern  matches  well with the DFT predicted $\beta$ band
  as clear from the overlaid band (green colour) in this image.  This $\beta$ band moves towards E$_F$ as temperature rises as marked by a gradual shifting
  of the DFT predicted band. 
 By varying the photon energy along the cut\#1, we obtain FS for the $\beta$ band in the k$_x$ - k$_z$ plane as displayed in Fig.\ref{fig1}(c).
ARPES images for few photon energies are displayed in Fig.\ref{fig1}(d).
In order to highlight the movement of the $\beta$ band, we overlay the same $\beta$ band (Fig.\ref{fig1}(e))
in the ARPES images of different photon energies by using a rigid shift in energy scale. This simple rigid shifting captures the ARPES 
data reasonably well between the photon energy 115 eV - 124 eV. On the other hand,
the linear type dispersion of the $\beta$ band starts changing 126 eV to 128 eV. Even in this scenario, the k$_x$ space shifting
of the $\beta$ band can still be roughly visualized by the linearly shifted $\beta$ band.
Actually, this $\beta$ band is  a Weyl band  which forms a peculiar FS in the k$_x$ - k$_z$ plane.
It is highly dispersive in the k$_x$ space around the WP ( k$_z$ = 0.013) in comparison to the
other  k$_z$ values as clearly demonstrated  in previous studies (Fig.2 of \cite{yuvilsoc} and Fig.1 of  \cite{hasan}).
 More detailed comparison of the DFT predicted
 bulk band structure including the k$_z$ dispersion of the $\beta$ band with the ARPES data of pristine
 and doped compounds can be found in our previous study \cite{HL}.

\subsection{Surface state: SS1 }

\begin{figure*}
\includegraphics[width=14cm,keepaspectratio]{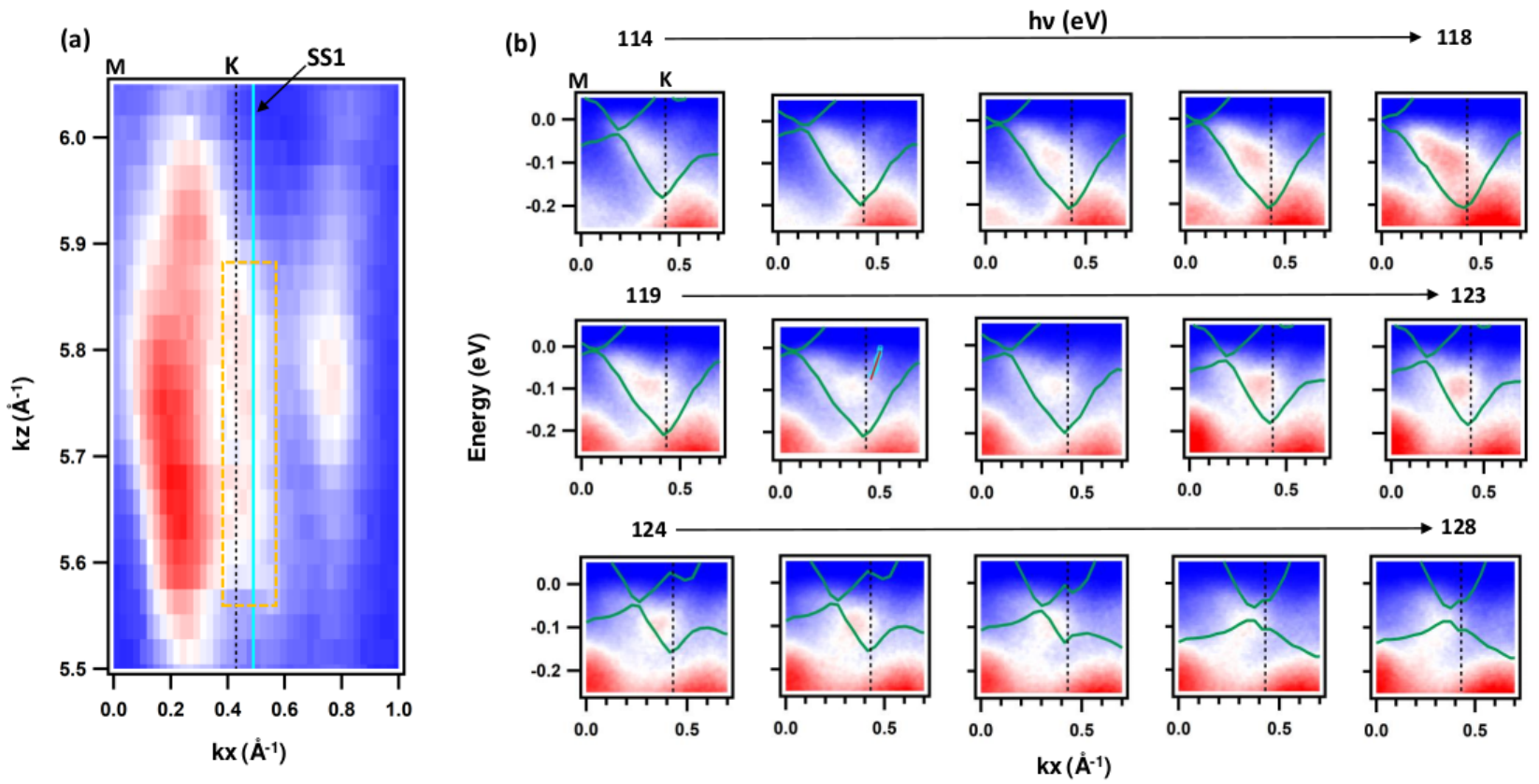}
\caption{\label{fig2}(a) The k$_x$-k$_z$ FS obtained by changing the photon energy at  cut\#2 (marked by a dotted line in Fig.\ref{fig1}(a)).
Here, the black and cyan colour lines refer to positions of K point and SS1 band. Region, where the SS1  is prominently visible is 
demarcated by an orange coloured rectangular box.
(b) ARPES images along the cut\#2 for  photon energies (114 -128 eV).
The blue coloured data points in the ARPES image of  120 eV shows the SS1 band dispersion which is fitted to
a line marked  by a cyan colour line.
The DFT predicted $\beta$ band (green colour) for the k$_z$ value corresponding  photon energy is plotted in the ARPES images of different photon energies
 to highlight the bulk $\beta$ band position.
 }
\end{figure*}
 
We focus on those  DFT predicted surface states which are located in a narrow region around
the K point in Co$_3$Sn$_2$S$_2$\cite{rajib,Sun,rossi}. 
The cut\#2 in Fig.\ref{fig1}(a) represents  the cut which passes through the K point.
Fig.\ref{fig2}(a) presents  the k$_x$ - k$_z$ FS obtained by changing the photon energy at this   cut\#2. 
We notice an intensity feature (marked by a cyan colour line) around the K point
 which remains independent of the photon energy variation. It is visible in a limited energy window marked by an orange 
coloured dotted box. ARPES images belonging to this energy window are displayed in Fig.\ref{fig2}(b) which inform that this feature is originated by
a tiny band exhibiting a linear dispersion. The blue coloured data points in the ARPES image of  120 eV shows its band dispersion which is fitted to
a line marked  by a cyan colour line. Due to its non zero  dispersion along the k$_z$ direction,  we assign it to a surface state band 1 denoted as SS1.
We have also plotted the DFT predicted bulk $\beta$ band  in these ARPES images of different photon energies 
for indicating  the close affinity of   SS1   with the  $\beta$ band.  
  
\subsection{SS1: thermally robust  }

\begin{figure*}
\includegraphics[width=14cm,keepaspectratio]{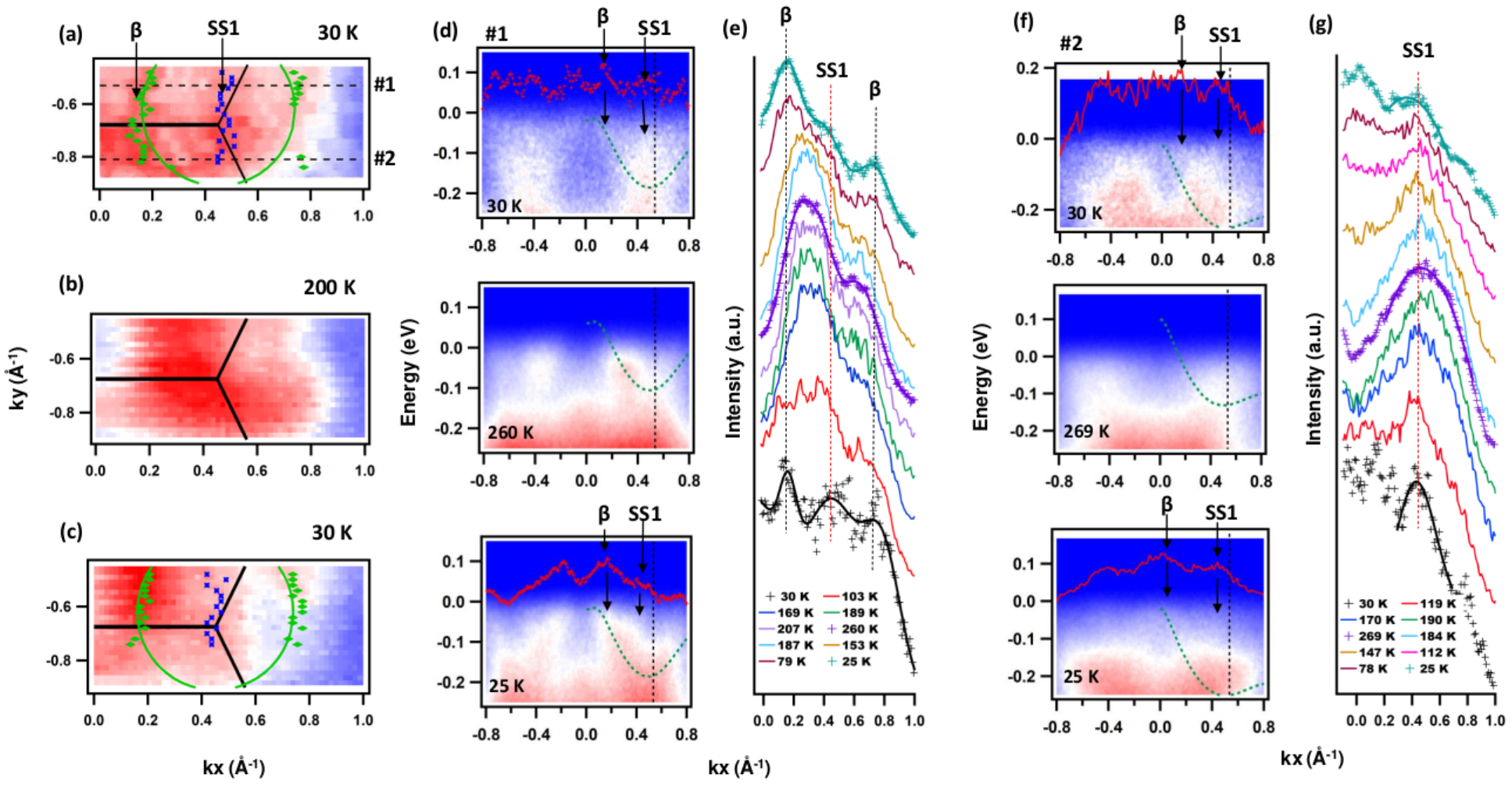}
\caption{\label{fig3} (a) $\rightarrow$  (b) $\rightarrow$   (c)  FS of  Co$_3$Sn$_2$S$_2$ collected at temperature 30 K $\rightarrow$  200 K $\rightarrow$  30 K.
The green and blue colour data points in (a) and (c) represent the positions of  $\beta$ and SS1 respectively obtained from
MDC data. To further highlight the $\beta$ band position, a green colour circle is drawn in these FSs.
(d) The ARPES images of cut\#1
for selected temperatures 30 K $\rightarrow$  260 K $\rightarrow$ 25 K of thermal cycle measurements.
(f) The ARPES images of cut\#2
for selected temperatures 30 K $\rightarrow$  269 K $\rightarrow$ 25 K of thermal cycle measurements.
The DFT predicted $\beta$ band (green colour) is superimposed in these ARPES images.
(e) and (g) stacking of  MDC profiles taken from the ARPES images
cut\#1 and \#2 respectively for different temperatures.
The black and red colour vertical dotted lines in (e) indicate the position of  $\beta$ and SS1 bands respectively.
A red colour vertical dotted line in (g) refers to the position of  the SS1 band.
MDC corresponding to selected temperatures in (e) and (g) 
 are fitted by three peaks and one peak Gaussian function
 respectively.  In the ARPES images 30 K and 25 K of panel (d and f),
 the MDC profile (red colour) take at binding energy at -0.01 eV from their
 respective images is superimposed to highlight the positions of the $\beta$ and SS1 (marked by black arrows).}
\end{figure*}  
  
Since, the SS1 feature is prominent at the photon energy 120 eV  a thermal cycle is performed
at this photon energy to test the thermal robustness of  the SS1.
The FSs of Co$_3$Sn$_2$S$_2$   are presented in   
Fig.\ref{fig3}(a (30 K) $\rightarrow$  b (200 K) $\rightarrow$  c (30 K)) close to the K point region.  
FS taken at initial 30 K temperature shows high intensity at the verge of BZ boundary originating from the SS1 (marked by the blue data points).
The SS1 feature  is surrounded by  intensity features belonging to  the $\beta$ band (marked by a green colour circle).
The intensity distribution  changes as temperature rises from 30 K to 250 K and it does not  recover fully  by going back to temperature 30 K.
Fig.\ref{fig3}(d) makes this point more clear by depicting the  ARPES images along the cut \#1  for few  temperatures of the thermal cycle.
In the starting image of 30 K  the SS1 is visible close to the BZ boundary in a narrow energy range of $\sim$ 80 meV. 
The DFT predicted  bulk $\beta$ band (green colour) shows high resemblance with the intensity pattern and reflects its closeness to the  SS1. 
As temperature rises,  the $\beta$ band starts moving  towards E$_F$  that obscures the SS1 at 260 K in comparison to the data 30 K. 
However, the SS1  feature  is partially resolved again in the ARPES image when the sample is cooled down again to 25 K. At this point,  its 
intensity   degrades as compared to the bulk  $\beta$ band during this process. This degradation is possibly the result of the surface contamination
due to the increased partial pressure under the thermal cycle. Such faster degradation of the surface state feature in comparison to the
bulk feature has also been witnessed previously in the case of Sr$_2$RuO$_4$\cite{dam}.

To further illustrate  the spectral weight reduction of the SS1 under the thermal cycle,  we stack  momentum density curves (MDC) in Fig.\ref{fig3}(e).
Here, MDCs are extracted from the ARPES images  of the thermal cycle data  at the energy position -0.01 eV. The red and black 
  vertical dotted lines  are drawn for marking the SS1 and  $\beta$ band positions. In the initial 30 K MDC (black colour), 
   the SS1 and $\beta$ band peaks are nearly equal but after the thermal cycle, the  $\beta$ band  peak becomes
   more prominent  than  the SS1 (25 K MDC, light green colour). On the other hand, 
   it is hard to resolve  the SS1 peak  from the  $\beta$ band  peaks at the higher temperature range (170 - 260 K).
   Where,  the   MDC peaks of the $\beta$ band  start overlapping to the   MDC peak of the SS1 due to
    shifting of the $\beta$ band towards E$_F$    and thereby,
  the  three peak MDC structure turns to the two peak MDC structure. 

The SS1 degradation  via the thermal cycle is also confirmed in the ARPES images along  cut \#2 depicted in panel (f) of Fig.\ref{fig3}. 
Intensity of the SS1 can be recognized in the vicinity of the BZ boundary  in the initial 30 K image
 and  its  small trace  is  left  at the end of the thermal cycle at 25 K image.
 Therefore,   the $\beta$ band becomes more    visible in this ARPES image of 25 K.
Again, we stack the MDCs  of various stages of the thermal cycle in Fig.\ref{fig3}(g), 
where one can observe that the SS1 peak becomes less intense after the thermal cycle  in the MDC data of 25 K (light green line)
as compared to the initial 30 K MDC data (black line).  
This existence of  SS1 in the vicinity of K point under the shadow of bulk $\beta$ band  is  further confirmed
by comparing  the ARPES data of LH polarisation with CL and CR polarisations (see Supp. Info. II, FigS2).

\subsection{Thermally robust  surface state: SS2 } 

\begin{figure*}
\includegraphics[width=12cm,keepaspectratio]{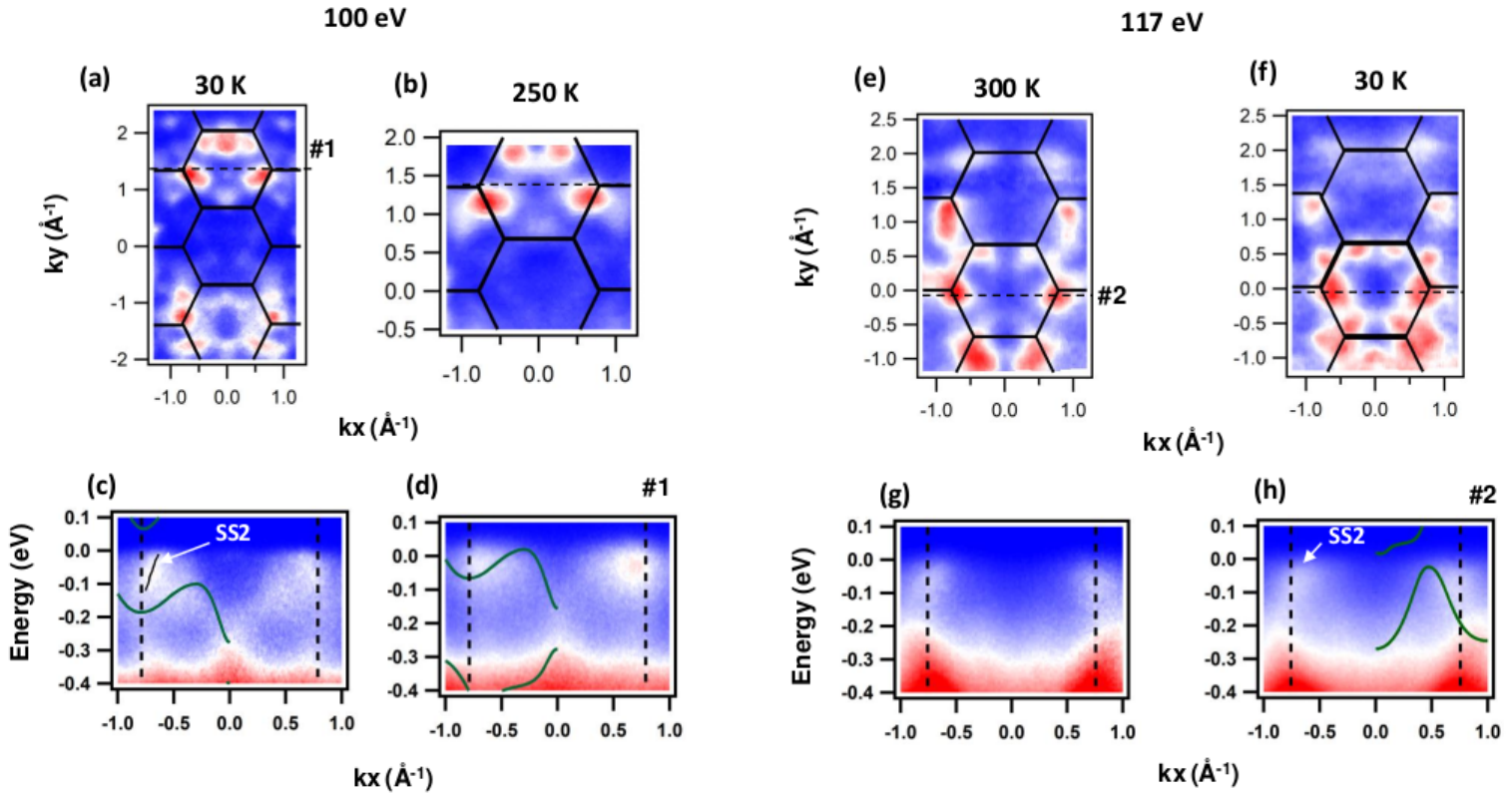}
\caption{\label{fig4} (a) and (b) FS of Co$_3$Sn$_2$S$_2$ taken   at temperature 30 K and 250 K by using LH polarised light of 100 eV
at GK1 orientation. 
(c) and (d) ARPES images along the cut\#1 for temperature 30 K and 250 K respectively.
(e) and (f) FS of Co$_3$Sn$_2$S$_2$ taken   at temperature 300 K and 30 K by using LH polarised light of 117 eV at GK2 orientation. 
(g) and (h) ARPES images along the cut\#2 for temperature 300 K and 30 K respectively.
The surface state dispersion is pointed out by the white arrows. The green colour  curve in these ARPES images represent the
DFT predicted band.
 }
\end{figure*}

At the same LH polarization and GK1 orientation, when photon energy is adjusted to 100 eV
the FS  intensity distribution  (Fig.\ref{fig4}(a)) looks quite different as compared to 117 eV (Fig.\ref{fig1}(a)).
It is the result of the k$_z$ dispersion
of the bulk bands as well as matrix element effects. Again focusing  at the K point (cut\#1), around which
intensity is high  (Fig.\ref{fig4}(c)). It is clear from this image that the intense feature around the K point is a 
result of a linearly dispersive  surface state band 2 (SS2) which has dispersion of  $\sim$ 100 meV   as shown by
a black colour line.
At this cut, the DFT calculated parabolic band occurs at slightly higher binding energy that makes the SS2 more distinct.
Moreover, this picture becomes blurry  at 250 K due to shifting of  the bulk band  towards E$_F$ as clear from Fig.\ref{fig4}(b and d).

We can also spot the DFT predicted triangular patch \cite{Sun} of the surface state in the central BZ of the FS collected
at 117 eV light at GK2 orientation. FSs of this orientation are  displayed in Fig.\ref{fig4}(e and f) 
 corresponding to  the freshly cleaved sample at 300 K
and  subsequently cooled sample at 30 K. Intensity plot along the cut\#2 from
these two FSs are depicted in Fig.\ref{fig4}(g and h), where we can notice a small and intense blob feature of the
SS2 at E$_F$ at 250 K which becomes more distinct  at 30 K. 
To further differentiate the bulk and surface character we make a 
comparative study by employing different light and polarisation that strongly supports the 
  SS2 presence  just around the K point (see Supp. Info. III, FigS3). In addition to this, the SS2 feature 
  is also found in the hole doped compounds within the
  resolution limit  (see Supp. Info. IV and V, FigS4 and S5).

\subsection{Thermally fragile  surface state: SS3 }  

\begin{figure*}
\includegraphics[width=14cm,keepaspectratio]{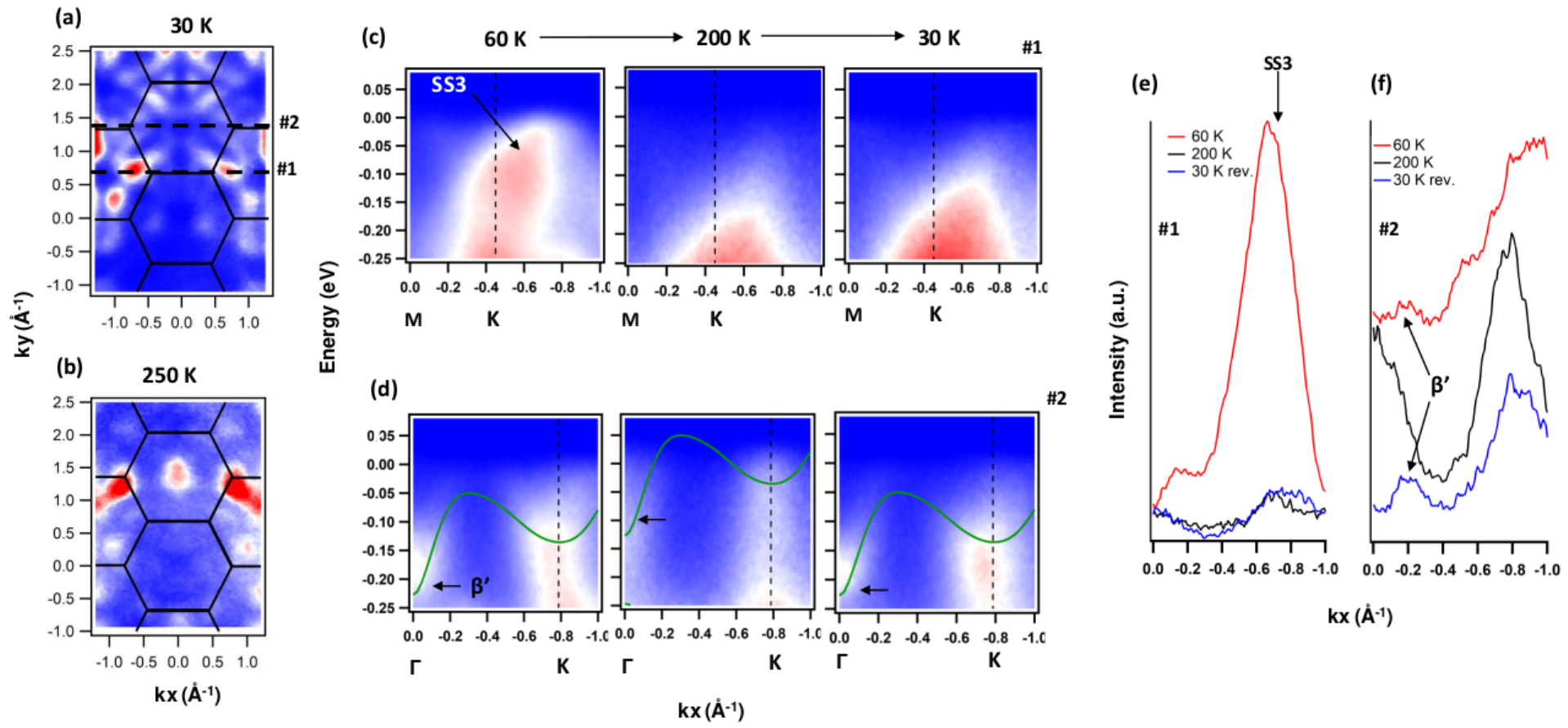}
\caption{\label{fig5} FS of Co$_3$Sn$_2$S$_2$ taken   at temperature 30 K (a) and 250 K (b) by using LV polarised light of 100 eV. 
 (c) and (d)  ARPES images along the cut \#1 and cut \#2 for temperature 60 K $\rightarrow$  200 K $\rightarrow$  30 K, where
 the SS3 and $\beta$' band are marked by arrows. 
 (e) and (f)  MDCs  taken from the ARPES images displayed in (c) and (d) respectively at energy   -0.01 eV, where peaks correspond to the
 SS3 and $\beta$' band are indicated by arrows.    }
\end{figure*}

Switching  from the LH to  LV polarisation discloses  additional surface state close to the K point.
Fig.\ref{fig5}(a) shows the FS of Co$_3$Sn$_2$S$_2$ collected by using LV polarised light of 100 eV    at temperature 30 K. 
It shows high intensity spots and some of them disappear in the FS data taken at 250 K (Fig.\ref{fig5}(b). 
Panel (c) and (d) of Fig.\ref{fig5}  display ARPES images along 
 cut \#1 and cut \#2 for temperatures 60 K $\rightarrow$  200 K $\rightarrow$  30 K.  
One can notice a high intensity band close to the K point in the binding energy range of $\sim$  100 meV along  the cut\#1. 
We  denote this as a surface state band 3 (SS3). This SS3
neither exists at high temperature (200 K)  nor it recovers after the thermal cycle (30 K).
 On the other hand, the DFT predicted parabolic band ($\beta$')  is well captured  in the ARPES image Fig.\ref{fig5}(d),
which represents the cut\#2. This $\beta$' band  has  larger intensity at its bottom part than its parabolic leg part close to  E$_F$. 
 This band moves towards E$_F$ by raising the temperature and it retreats to its original position
after cooling  the sample back to 30 K. 

To highlight this different behaviour of the bulk and SS3 bands under the thermal cycle,
we compare MDCs taken from the ARPES images 60 K (red) $\rightarrow$  200 K (blue) $\rightarrow$  30 K (black) at the energy position -0.01 eV 
 in  Fig.\ref{fig5}(e) and (f) for cut\#1 and cut\#2 respectively.
The MDC peak of the  bulk band $\beta$'  
 shifts at 250 K with respect to 30 K and recovers its position after the thermal cycle with comparable intensity in  Fig.\ref{fig5}(f).
Unlike this, the  intensity of the SS3 falls drastically at the  MDC profile of 250 K  as compared to the initial 60 K data
 and it does not rise   by subsequent 
 cooling of the sample to 30 K (Fig.\ref{fig5}(e)).
 We also track the spectral weight evolution of the SS3 and $\beta$'
  by plotting  the energy dispersive cut (EDC)  extracted from the thermal cycle data,
 which depicts the sharp reduction
 of the SS3 spectral weight  $\simeq$ T$_c$ and  thermal robustness of the $\beta$' (Supp. Info. VI, FigS6). The strong reproducibility of the bulk feature $\beta$' under the thermal cycle
somehow indicates that it is less probable that the beamspot moves significantly from its original position over the sample surface under the thermal cycle due to
the sample expansion/contraction.
So, the drastic reduction of the SS3 spectral weight $\simeq$ T$_c$ at the heating cycle
and its non-reproducibility at the subsequent cooling cycle is likely connected  to the degradation of the surface quality under the thermal cycle.

\subsection{ Gap feature in the SS3 } 

\begin{figure*}
\includegraphics[width=12cm,keepaspectratio]{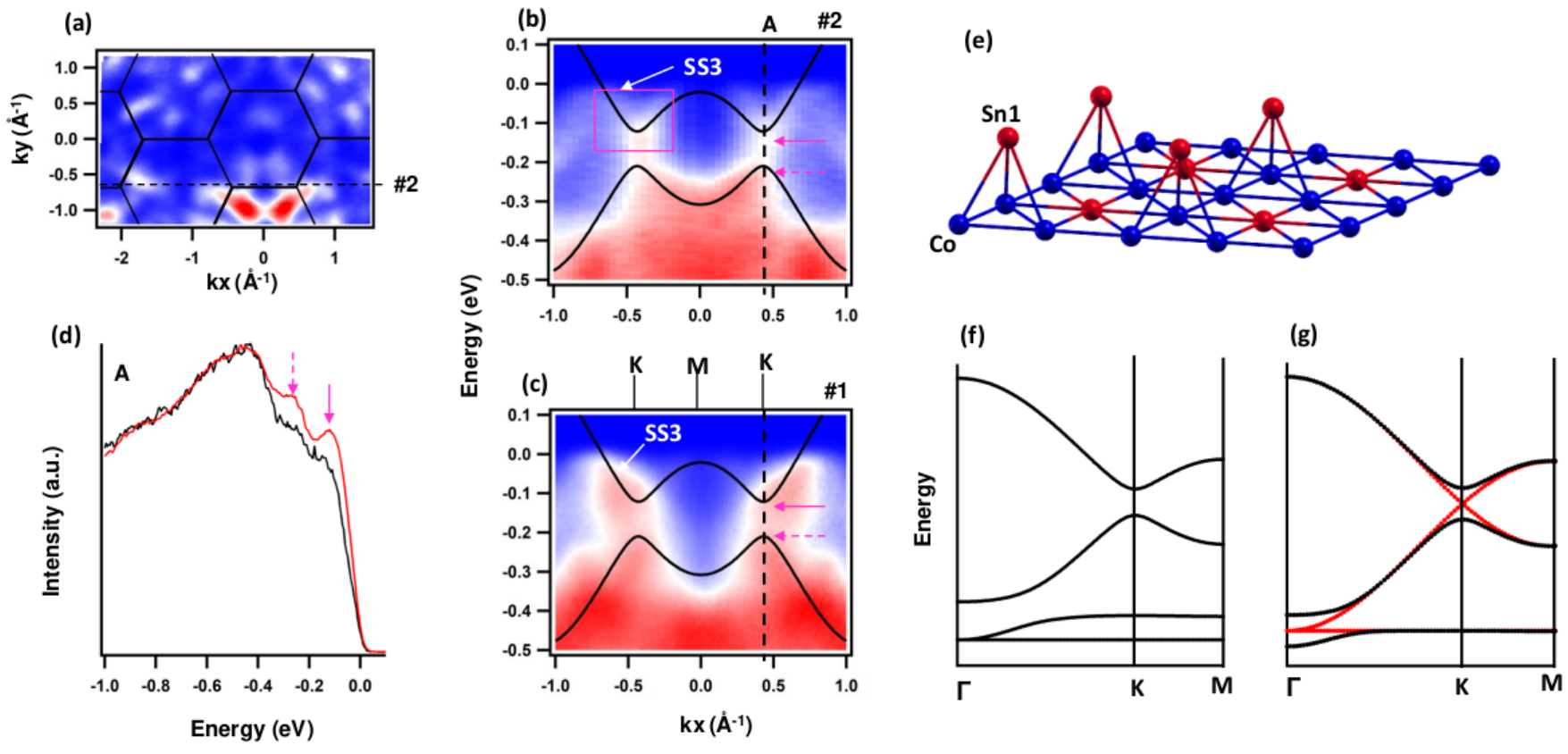}
\caption{\label{fig6} (a) FS of Co$_3$Sn$_2$S$_2$ taken   at temperature 30 K  by using LV polarised light of 100 eV at GK3 orientation. 
 (b)  ARPES images along the cut \#2 for temperature 30 K, where the
 SS3  surface state  is marked by an arrow. (c) ARPES images along the cut \#1 shown in Fig.\ref{fig5}(a).
(d) EDCs extracted from the image (b) in red  and the image (c) in black. 
The vertical dotted lines (A) in (b) and (c) indicate  positions of the EDCs extraction shown in the (d) and
 the magenta colour arrows in (b), (c) and (d) indicate gap edges. 
 (e) A schematic picture showing kagome network of Co atoms (blue). There are two Sn atoms, one lies in the centre of the
 Co kagome network and another Sn atom (Sn1) is located above this kagome network. (f) Tight binding result that shows a gap opening scenario
 in the band structure of the Co kagome network when Sn1 atom hybridizes with the  Co atoms. 
 (g) Band structure of the kagome network with (black) and without (red) spin-orbit coupling which also indicates a possibility
 of gap opening at the K point due to the spin-orbit coupling effects.
 }
\end{figure*}

In the ARPES data of Co$_3$Sn$_2$S$_2$, the FS intensity distribution is quite sensitive to the sample 
orientations with respect to the incident light (Supp. Info. I and VI , FigS1 and S7).
  Fig.\ref{fig6}(a) exhibits the FS map of Co$_3$Sn$_2$S$_2$ taken at the GK3 orientation
by using  100 eV light of LV polarisation at 30 K. In this orientation, intense spots are found in the lower part of the BZ.
 ARPES intensity plot taken from  this region (cut\#2) is shown in Fig.\ref{fig6}(b).  In this image
 the SS3 appears as  a tiny cone  at the K point lying at E$_F$  by a red colour box.
 Furthermore, a parabolic dispersion is found at deeper energy (-0.2 eV)  along the K-M-K.
  The same cut  taken from the FS data of
GK1 orientation (cut\#1 in Fig.\ref{fig5}(a)) is depicted in Fig.\ref{fig6}(c), where  only one side of the SS3
is mainly intense.   The SS3 intensity along the M direction and the parabolic band part are almost suppressed in this orientation as compared to
Fig.\ref{fig6}(b). Intensity distribution between the parabolic band and the SS3 at the K point is not smooth,
which indicates the possibility of a gap between these two states at the K point.
We display EDC in Fig.\ref{fig6}(d)  to identify the gap feature. Here, the EDCs are taken from the image
Fig.\ref{fig6}(b) (red)  and Fig.\ref{fig6}(c) (black) at the K point (marked by a dotted line A in Fig.\ref{fig6}(b)).
 In both the cases, two hump features, clearly separated in the energy scale are observed. 
 These hump features correspond to the bottom
of the SS3 and top of the parabolic band at the K point as marked by the arrow signs in Fig.\ref{fig6}(b and c).
We model these surface states by a kagome based tight binding model made of Co atoms where the gap at the K point 
arises due to hybridisation Sn terminated surface atom with the underlying Co atoms as shown in Fig.\ref{fig6}(e and f).
However, this gap opening feature could also be  modelled by the SOC effect in the
kagome band structure\cite{franz} as clear from Fig.\ref{fig6}(g).
More detail investigation of this gap feature will be performed in future experiments.

In addition to this, one can notice bright spots in
the FS (Fig.\ref{fig6}(a)) on both  sides of the cut\#2. ARPES images along the cuts passing these spots
display linearly dispersive intense bands (Supp. Info. VII, FigS7).
In terms of their location from the K point, these spots match with the intense
Fermi arc patch seen at 20 K in the data of  Belopolski {\it et al.}\cite{hasan}.  
These intense spots including the SS3 and parabolic states are not visible on the freshly cleaved data taken at 300 K 
and do not appear by cooling the sample to 30 K (Supp. Info. VIII, FigS8). Furthermore,
these  states are also absent in the In and Fe doped compounds (Supp. Info. A, FigS1-D and E). 
However, we found these states in the pristine compound three times on the freshly cleaved surface, where
cleaving were performed at cooled environment (30 K). It could be possible that low temperature supports to
a specific termination out of three possible terminations, as STM 
experiments have also claimed that the Co terminated face is less probable to find in comparison to
the Sn and S terminations. This type of control to get preferentially different kinds of surface termination 
via sample cleaving done at low temperature or
high temperature has been observed  in weak topological insulator Bi$_{12}$Rh$_3$Ag$_6$I$_9$ 
that also consists of a kagome network of Bi buried in the bulk structure\cite{yohnas}.

\begin{figure*}
\includegraphics[width=8cm,keepaspectratio]{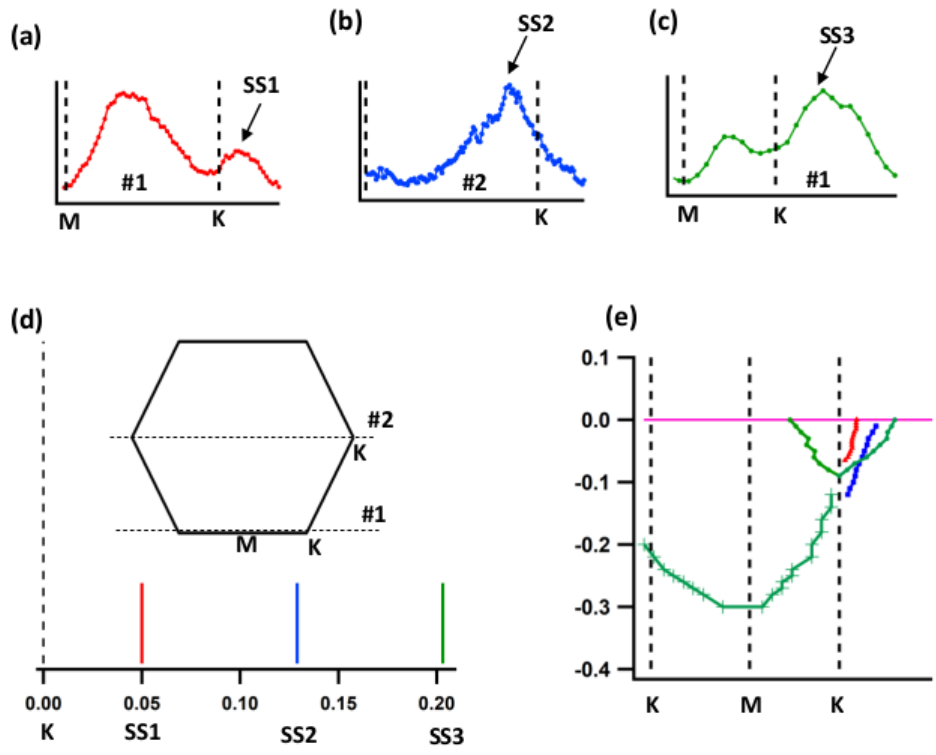}
\caption{\label{fig7}(a), (b) and (c) MDC extracted from the ARPES images Fig.\ref{fig2}(b), Fig.\ref{fig4}(c) and Fig.\ref{fig6}(b)
respectively at E$_F$, where peak corresponds to the
 SS1, SS2, and SS3 surface states  are indicated by the  arrows.  
 (d) The position of the SS1 (red) and SS3 (green) from the K point along the cut\#1, and SS2 (blue) along the cut\#2. 
 (e) Energy vs momentum dispersion of SS1 (red), SS2 (blue) and SS3 (green) obtained from the ARPES images 
Fig.\ref{fig2}(b), Fig.\ref{fig4}(c) and Fig.\ref{fig6}(b)
respectively.  }
\end{figure*}

\section{Summary} 
In this study, we  present our findings related to  possible surface states that can exist close to the K point
in Co$_3$Sn$_2$S$_2$ based on our detailed ARPES experiments.
Fig.\ref{fig7}(a, b and c) show the MDCs profile of three different surface states {\it i. e.}
the SS1, SS2 and SS3 found in our study. The position of these surface states from the K point is illustrated in Fig.\ref{fig7}(d),
whereas their energy dispersion is shown in Fig.\ref{fig7}(e). The origin of these three surface states
can be understood with the surface band structure tied with three different surface terminations (S, Sn and Co)
as found in the DFT calculations and STM measurements\cite{rajib,Sun,rossi}.
The S terminated surface state lies very close to the  K point
(Fig.S4 B (i) of \cite{yuvil} and Supp. Info. Fig.3 of \cite{rossi})  matches with the SS1 in our case.
 This SS1 survives during the thermal cycle measurements, however
 it becomes  faint at the end of the  thermal cycle.

On the other hand, the Sn terminated face exhibits a surface state (Fig.S4 B (ii) of \cite{yuvil} and Supp. Info. Fig.2 of \cite{rossi}) 
 that matches with the SS2  dispersion 
which  is clearly visible below  T$_c$, but its precise extraction   at high temperature 
is limited due  to shifting of the bulk bands towards E$_F$. 
Within the resolution limit the SS2 signature is visible above T$_c$ which could be 
linked to its Z$_2$ type topological nature as reported earlier\cite{yuvil1}. 
 The DFT predicted  surface state of the Co termination ( Supp. Info. Fig.4 of \cite{rossi}
and Fig.S7 of \cite{rajib})  resides  farther from the K point as compared to 
 the S and Sn terminated surface states. This prediction goes well with the SS3 location found in our
 ARPES data obtained with LV polarisation.
This SS3 is not robust against the thermal cycle. 
This different  reactivity of the SS2 (thermally robust) and the SS3 (thermally fragile)
is also visible against the doping. One hand, there is no clear signature of the   SS3
in Co$_3$Sn$_{1.56}$In$_{0.44}$S$_2$ and Co$_{2.58}$Fe$_{0.42}$Sn$_2$S$_2$. On the other hand,
there is a convincing impression for the occurrence of SS2   in these compounds.
This different behaviour possibly related to the different surface potential associated with different surface terminations\cite{rajib}.

As clear from our ARPES data, that the  intensity distribution not only
varies among different BZs but is also quite sensitive to experimental geometry, polarisations and photon energy.
Therefore, it is meaningful to mention that the comparison of the surface states found in our experiments with
previous works is not absolute. The DFT calculations show clear connectivity of the Fermi arc
between the two WPs located in the same BZ and alternative BZs for the Sn and Co terminated faces
 respectively which is not the case for S terminated  surface\cite{rossi,yuvil}. The direct experimental mapping of these DFT predictions is
 hard through  ARPES measurements  due to the Fermi arcs  located above E$_F$. However,
 traces of these states are present in a narrow occupied region around the K point which  we have identified in
 terms of the SS2, SS3 and SS1. Thus, our current findings in the context of existing literature has
 strong implications to understand the thermal stability of the Fermi arc related surface states in Co$_3$Sn$_2$S$_2$
  formed on its different surface terminations.

\section{Acknowledgment}This work benefited from financial support by Investissement d’Avenir LabEx PALM (Grant No.ANR-10-LABX-0039-PALM).
Author would like to thank Veronique Brouet for constant support during the experiments and stimulating discussions.
I am thankful to Dorothee Colson and Anne Forget for providing high quality crystals, and beamline staff Patrick Le Fevre and 
Francois Bertran    for their cordial support. I greatly acknowledge Würzburg-Dresden Cluster of Excellence ct.qmat
for financial support under the Hallwachs-Röntgen Postdoc fellowship programme.
I am thankful to SOLEIL synchrotron to allocate beamtimes for the ARPES measurements at CASSIOPEE-B beamline
 under the proposal number 20210510 and 20220188.

\end{document}